\documentclass[conference]{IEEEtran}
\IEEEoverridecommandlockouts
\usepackage{cite}
\usepackage{amsmath,amssymb,amsfonts}
\usepackage{algorithmic}
\usepackage{graphicx}
\usepackage{textcomp}
\usepackage{xcolor}
\usepackage[nolist]{acronym}
\usepackage{subcaption}
\usepackage{dirtree}

\def\BibTeX{{\rm B\kern-.05em{\sc i\kern-.025em b}\kern-.08em
    T\kern-.1667em\lower.7ex\hbox{E}\kern-.125emX}}
\begin{document}
    
\title{A massive MIMO-based CSI Dataset for Wireless UE Tracking
\thanks{The present work has received funding from the Smart Networks and Services Joint Undertaking (SNS JU) under the European Union's Horizon Europe Research and Innovation programme under Grand Agreement No 101192750 (6G-DALI). The work of Georgios Mystriotis was was supported by the European Union’s Horizon Europe research and innovation programme under the Marie Skłodowska-Curie project SpecX, grant agreement No. 101226491. The work of Robbert Beerten was funded by the 6G-MIRAI project, which has received funding from the European Union under Grant Agreement No. 101192369. The work of Qing Zhang was funded by the EU-HORIZON-MSCA-2022-DN No. 101119652 (6thSense).}
}

\author{\IEEEauthorblockN{Luisa Schuhmacher$^*$, Georgios Mystriotis$^*$, Robbert Beerten$^*$, Achiel Colpaert$^\mathsection$, Qing Zhang$^*$,\\ Hazem Sallouha$^*$, and Sofie Pollin$^{*,\mathsection}$}
\IEEEauthorblockA{$^*$ Department of Electrical Engineering (ESAT), KU Leuven, Leuven, Belgium,\\ $^\mathsection$ Imec, Leuven, Belgium\\ Email: \{firstname\}.\{lastname\}@kuleuven.be}
}

\maketitle
\begin{acronym}

\acro{BS}{Base Station}
\acro{CIR}{Channel Impulse Response}
\acro{CSI}{Channel State Information}
\acro{FOV}{Field of View}
\acro{ISAC}{Integrated Sensing and Communication}
\acro{MIMO}{Multiple-Input Multiple-Output}
\acro{LoS}{Line-of-Sight}
\acro{UE}{User Equipment}
\acro{ULA}{Uniform Linear Array}
    
\end{acronym}

\begin{abstract}
Channel State Information (CSI) obtained from massive Multiple-Input Multiple-Output (MIMO) systems has emerged as a valuable source of information for localization, tracking, and wireless sensing applications. Recent advances in machine learning have increased the demand for realistic and accurately labeled CSI datasets that enable the development and benchmarking of data-driven tracking algorithms. This paper presents a new massive MIMO CSI dataset for User Equipment (UE) tracking collected using the 64-antenna KU Leuven massive MIMO testbed and a motion-capture system providing accurate ground-truth positions. The dataset comprises measurements in three indoor room layouts with varying obstruction levels and includes static, robotic, human-carried, and multi-user scenarios. Mobile measurements contain both structured robot trajectories and natural human movement patterns with varying speeds. Each experiment is repeated three times to facilitate reproducible evaluation and robustness analysis. In total, the dataset contains over 45 minutes of synchronized CSI and position measurements. The combination of controlled obstacle layouts, multiple UE types, multi-user experiments, and motion-capture ground truth makes the dataset a valuable benchmark for CSI-based localization, tracking, sensing, and machine learning research.
\end{abstract}


\section{Introduction}\label{introduction}
The proliferation of location-aware services, autonomous systems, and intelligent wireless networks has significantly increased the demand for accurate and reliable \ac{UE} tracking techniques \cite{Hu2024Cross-Domain, Zhang2026WiLoc:}. Within the context of beyond-5G and emerging 6G networks, massive \ac{MIMO} systems are expected to play a central role not only in providing high-capacity communications but also in enabling location-aware and sensing-assisted functionalities \cite{Colpaert2022Massive, sibren}. To this end, data-driven \ac{UE} localization and tracking based on wireless channel measurements have attracted considerable attention due to their potential to operate without additional sensing hardware, leveraging the existing communication infrastructure \cite{Hu2024Cross-Domain, Colpaert2022Massive, Wiesmayr2025CSI-Based}. In particular, \ac{CSI} obtained from massive \ac{MIMO} systems contains rich spatial, temporal, and multipath characteristics that can be exploited for \ac{UE} tracking and for understanding environmental dynamics \cite{Colpaert2022Massive, sibren}.

Recent advances in machine learning have further accelerated research on data-driven \ac{CSI}-based localization and tracking. Deep learning models, recurrent architectures, and transformer-based approaches have demonstrated promising performance when trained on large-scale \ac{CSI} datasets \cite{Butt2021ML-Assisted, Cominelli2022On, sibren}. However, the development and objective evaluation of such methods are often hindered by the limited availability of publicly accessible datasets collected in realistic deployment conditions \cite{Zhang2026WiLoc:}. Many labeled existing datasets are generated through simulations or controlled laboratory measurements, which may not adequately capture the complexity of real-world propagation environments, including dynamic multipath behavior, blockage effects, and  multiple \ac{UE}s \cite{Colpaert2022Massive}. Consequently, there remains a need for comprehensive measurement datasets that facilitate the development and benchmarking of robust \ac{CSI}-based tracking algorithms.

To address this gap, this paper presents a massive \ac{MIMO} \ac{CSI} dataset for \ac{UE} tracking collected using a 64-antenna testbed arranged as a \ac{ULA} and a motion-capture system providing position labels with $<1$ mm positioning error. The dataset comprises measurements in three indoor layouts with increasing obstruction levels (zero, one, and two obstacles) and includes static, robot-mounted, human-carried, and multi-user scenarios. The robot follows a predefined trajectory, while the human follows a distinct trajectory with varying walking speeds. Each experiment is repeated three times to support reproducible evaluation. By combining realistic mobility, controlled environmental variations, and accurate ground-truth positions, the dataset provides a benchmark for \ac{CSI}-based tracking, localization, sensing, and machine-learning research.

The main contribution of this work is a real-world massive \ac{MIMO} \ac{CSI} dataset for \ac{UE} tracking, collected using a practical testbed with the following key characteristics:
\begin{itemize}
    \item Systematic environmental variation through three room layouts featuring zero, one, and two obstacles.
    \item Diverse mobility scenarios, including static, robotic, human-carried, and simultaneous multi-\ac{UE} measurements.
    \item High experimental repeatability, achieved through fixed trajectories and three repetitions of every measurement scenario.
\end{itemize}
The dataset can serve as a benchmark resource for the development and evaluation of \ac{CSI}-based localization, tracking, sensing, and machine learning algorithms. By making this dataset available\footnote{https://doi.org/10.48804/UUJCHK} to the research community, we aim to support the development of more accurate, robust, and most importantly reproducible data-driven \ac{CSI}-based \ac{UE} tracking solutions for future indoor wireless networks.

The remainder of this paper is organized as follows. Section \ref{background} reviews related \ac{CSI} datasets and positions the proposed dataset with respect to existing measurement and simulation-based resources. Section \ref{setup} describes the experimental setup, including the massive \ac{MIMO} testbed, motion-capture system, and measurement scenarios. Section \ref{postprocessing} details the post-processing procedures applied to the \ac{CSI} and position measurements. Section \ref{description} presents the dataset organization and file structure. Section \ref{use} discusses potential applications and example use cases of the dataset. Finally, Section \ref{conclusions} concludes the paper and outlines future research directions.

\section{Background and Existing Datasets}\label{background}
\begin{table*}[ht]
\vspace{0.03in}
\caption{Comparison of publicly available \ac{CSI} datasets.}
\label{tab:dataset_comparison}
\centering
\begin{tabular}{lcccccc}
\hline
Dataset &
Measured &
UE Mobility &
Multi-User &
Controlled Obstacles &
Main Focus &
Ref. \\
\hline

Ultra Dense
& \checkmark
& $\times$
& $\times$
& Partial (nomadic humans)
& Static localization
& \cite{Colpaert2022Massive} \\


DICHASUS
& \checkmark
& \checkmark
& Limited
& $\times$
& General \ac{CSI} acquisition
& \cite{dichasus2021} \\




DeepMIMO
& $\times$
& Configurable
& Configurable
& Simulated
& Simulation benchmark
& \cite{alkhateeb2019deepmimo} \\

5G NR Positioning
& $\times$
& $\times$
& $\times$
& Simulated
& Positioning
& \cite{jsat-pb50-21} \\

\textbf{Proposed Dataset}
& \checkmark
& \checkmark
& \checkmark
& \checkmark (0/1/2 obstacles)
& \textbf{CSI-based \ac{UE} tracking}
& \\

\hline
\end{tabular}
\end{table*}

Massive \ac{MIMO} systems provide high spatial resolution by exploiting large antenna arrays, allowing wireless channels to contain detailed information about the location and movement of \ac{UE} \cite{Al-Tous2022Channel, Xu2024Swin-Loc:}. As wireless networks evolve toward \ac{ISAC}, \ac{CSI} has emerged as a valuable source of information for localization, tracking, environmental sensing, and mobility prediction in addition to its traditional role in communication.

Recent advances in machine learning have further accelerated \ac{CSI}-based sensing research. Supervised approaches have demonstrated accurate localization from \ac{CSI} fingerprints \cite{Zhang2022CSI-Fingerprinting, Gonultacs2020CSI-Based, Wang2016CSI-Based}, while self-supervised techniques such as channel charting can recover the relative geometry of user trajectories directly from channel measurements \cite{Studer2018Channel, Ferrand2020Triplet-Based}. These developments have created a growing demand for large-scale datasets containing realistic \ac{CSI} measurements and accurate ground-truth position information.

Few open datasets using massive \ac{MIMO} have been introduced to support research on \ac{CSI}-based localization, sensing, and wireless machine learning. While these datasets provide valuable resources, they differ considerably in terms of mobility, environmental diversity, and tracking capabilities.

The Ultra Dense Indoor MaMIMO \ac{CSI} Dataset \cite{Colpaert2022Massive} is a widely used 64-antenna massive \ac{MIMO} measurement dataset containing densely sampled location-labeled \ac{CSI} measurements acquired using CNC-controlled positioning. Besides static localization measurements, it includes a nomadic scenario where humans move through the environment and create dynamic blockages. However, the \ac{UE}s remain fixed and only four \ac{UE} locations are considered, limiting its applicability for continuous tracking. Our dataset extends this concept by introducing moving robot and human \ac{UE}s, repeatable trajectories, and multiple obstacle configurations.


The DICHASUS dataset \cite{dichasus2021} collection also provides mobility measurements with accurate position labels and massive \ac{MIMO} channel data. While it offers diverse indoor and outdoor scenarios, it is intended as a general-purpose \ac{CSI} resource rather than a structured benchmark for tracking performance under controlled environmental changes.




Finally, simulation-based datasets such as DeepMIMO \cite{alkhateeb2019deepmimo} and the 5G NR Positioning Dataset \cite{jsat-pb50-21} provide scalable and reproducible channel data with precise ground-truth labels. Nonetheless, they cannot capture real-world propagation dynamics, hardware impairments, and human-induced channel variations.

A comparison of the proposed dataset with existing publicly available \ac{CSI} datasets is provided in Table \ref{tab:dataset_comparison}. While prior datasets offer valuable resources for localization, channel charting, sensing, and wireless machine learning, they typically lack one or more of the key characteristics required for systematic \ac{UE} tracking research, such as continuous user mobility, repeatable trajectories, controlled obstacle variations, multi-user measurements, or accurate motion-capture-based ground truth. The proposed dataset combines all of these aspects within a single 64-antenna massive \ac{MIMO} measurement campaign, providing a dedicated benchmark for \ac{CSI}-based \ac{UE} tracking.

\section{Experimental Setup}\label{setup}
The measurements combine \ac{CSI} captured using a 64-antenna massive \ac{MIMO} testbed with accurate position information obtained from a motion-capture system. \ac{CSI} acquisition, motion-capture recording, and robotic \ac{UE} deployment were synchronized using an automated measurement script. The script initiates the \ac{CSI} and motion-capture systems with sub-nanosecond precision. While minor timing offsets between the two systems may persist, these are deemed negligible for the purpose of these measurements.

Particular attention is given to creating controlled yet realistic tracking scenarios that enable systematic studies of mobility, blockage, and multi-user interactions.

\subsection{Massive MIMO}
The measurements were collected using the KU Leuven massive \ac{MIMO} testbed \cite{Colpaert2022Massive}. The \ac{BS} comprises 64 patch antennas with 6 dB gain arranged in a \ac{ULA}. 
\subsubsection{Hardware specifications}
The antenna array is connected to 32 NI USRP-2942R software-defined radios, each providing two RF chains, and managed by a centralized processing unit. The \ac{UE} for the static \ac{UE} and the human \ac{UE} are also implemented using NI USRP-2942R devices, enabling synchronized channel measurements between the \ac{UE}s and the \ac{BS}. For this reason, both \ac{UE}s and the \ac{BS} via cable to an external reference clock. As a third cable for the robot was not feasible in this multi-user environment with obstacles, a custom \ac{UE} \cite{mobileue} based on a USRP-E320 was used. Since this custom \ac{UE} does not have a reference input clock and since it is only coarsely synchronized to the frame schedule of the \ac{BS}, extra synchronization of the data is performed during post-processing.

\subsubsection{Measurement setup}
\begin{figure}
    \centering
    \begin{subfigure}{0.28\textwidth}
        \includegraphics[width=\textwidth]{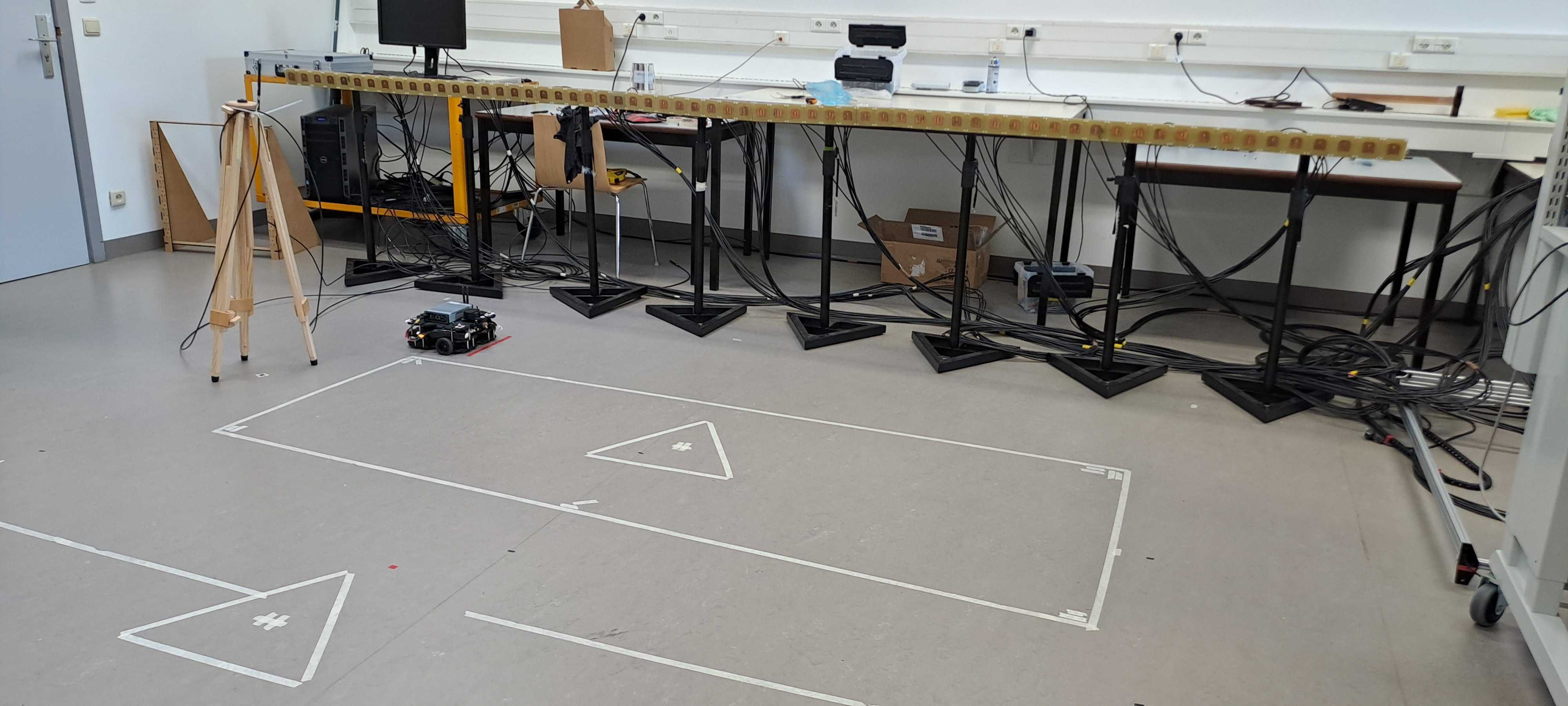}
        \caption{Antenna arrangement as a \ac{ULA} facing the measurement area.} 
        \label{fig_ula}
    \end{subfigure}
    \begin{subfigure}{0.1685\textwidth}
        \includegraphics[width=\textwidth]{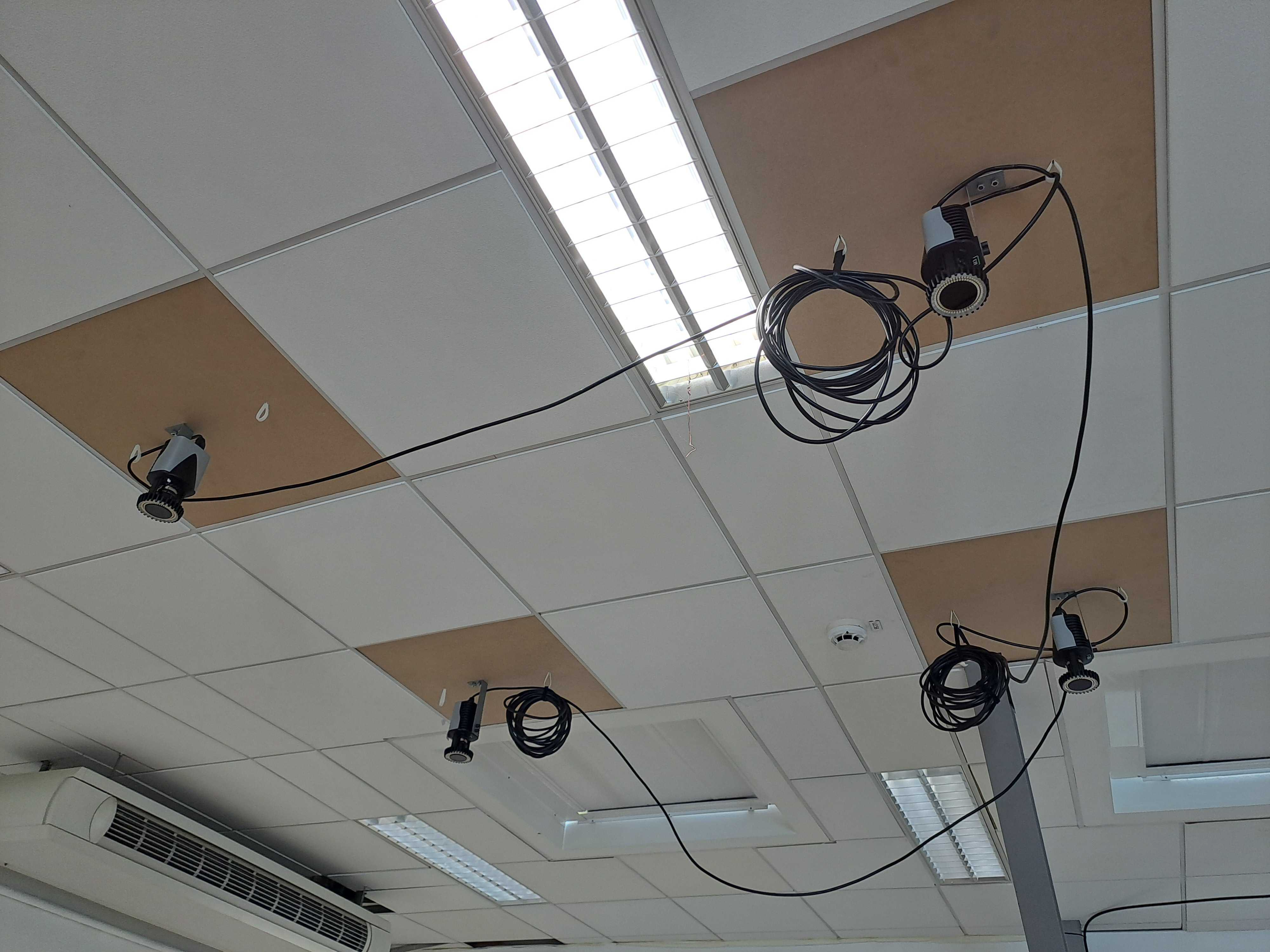}
        \caption{Setup for 2D coordinate capture.} 
        \label{fig_mocap}
    \end{subfigure}
    \caption{Measurement setup for \ac{CSI} and position capturing.}
    \label{fig:setup}
\end{figure}

The measurement setup of the \ac{ULA} is shown in Fig. \ref{fig_ula}. For all measurements, the \ac{BS} was configured as a 64-element uniform linear array positioned along one side of the measurement area. The antennas were configured to operate at a center frequency of 2.61 GHz, with 100 subcarriers spanning an 18 MHz bandwidth. \ac{CSI} was collected from one or more \ac{UE}s under different mobility and environmental conditions. To enable realistic tracking experiments, \ac{UE}s were mounted either on a TurtleBot3 Waffle Pi or carried by a human user. For the static \ac{UE}'s experiments, 5 seconds of \ac{CSI} were captured at a sampling rate of 2 kHz, resulting in 10,000 samples for each measurement. For the other experiments, containing only robot \ac{UE}, only human \ac{UE} and all three \ac{UE}s simultaneously,  100 seconds of \ac{CSI} were captured at a sampling rate of 100 Hz, matching the motion-capture system's sampling rate, which resulted in 10,000 samples for each measurement. 

\subsection{Motion-Capture}
To obtain accurate ground-truth position labels for all mobility experiments, a motion-capture system was deployed alongside the wireless measurement setup.
\subsubsection{Hardware specifications}
The system is built on the Qualisys Miqus marker-based multi-camera motion-capture system, specifically utilizing four Miqus M3 cameras arranged in a daisy-chain configuration. Data were sampled at 100 Hz throughout each experiment and saved for post-processing.

\subsubsection{Measurement setup}
While typically used for 3D tracking, our application required only 2D (XY) positions. To achieve this and minimize light reflections, the cameras were positioned perpendicular to the floor (\ref{fig_mocap}). Because each camera independently captures the 2D coordinates of the markers within its \ac{FOV}, the data must be unified into a global coordinate system. This was accomplished by establishing a shared reference point across all cameras and adjusting for their relative positions. Active tracking was enabled by placing markers on each \ac{UE}. Additionally, coordinate readings were adjusted during post-processing to account for height differentials between tracked objects of varying vertical profiles (e.g., human vs. robot subjects).

\subsection{Trajectories, obstacles and UEs}
\begin{figure}
    \centering
    \begin{subfigure}{0.24\textwidth}
        \includegraphics[width=\textwidth]{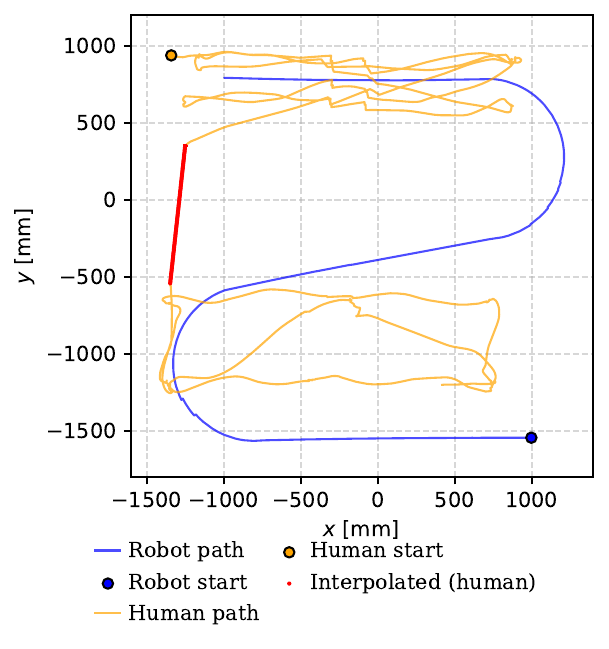}
        \caption{Trajectories of the human \ac{UE} and robot \ac{UE}.}
        \label{fig_traj}
    \end{subfigure}
    \begin{subfigure}{0.24\textwidth}
        \includegraphics[width=\textwidth]{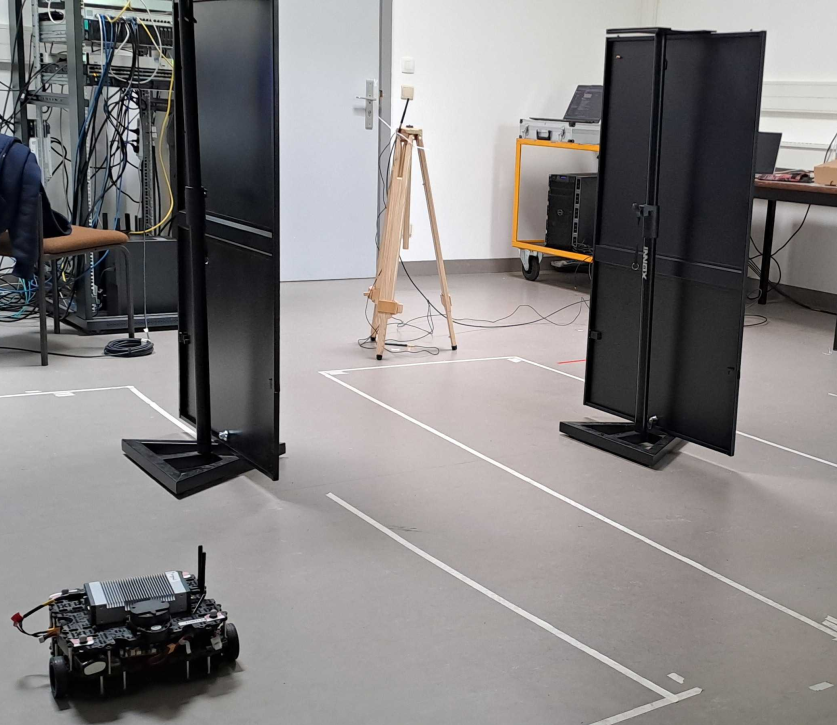}
        \vspace{0.2mm}
        \caption{Placement of the two metal plates for experiments with two obstacles.}
        \label{fig_obs}
    \end{subfigure}
    \caption{Trajectories and obstacles during the experiments.}
    \label{fig:traj_and_obs}
\end{figure}

The dataset contains four \ac{UE} configurations: static \ac{UE} only, robot \ac{UE} only, human \ac{UE} only, and a multi-user scenario containing all three \ac{UE}s simultaneously.
The robot-mounted \ac{UE} follows a predefined trajectory using a TurtleBot3 Waffle Pi platform. The human participant follows a separate predefined route indicated by markings on the floor. Unlike the robot trajectory, the human trajectory contains variations in velocity, including periods of normal walking, running, and standing still. The resulting trajectories captured by the motion-capture system and interpolated where necessary (described in Section \ref{postprocessing_mocap}) are shown in Fig. \ref{fig_traj}.

To investigate the impact of environmental complexity, measurements were conducted under three room layouts: no obstacles, one obstacle, and two obstacles. The obstacles consist of metal plates placed inside the measurement area, as illustrated in Fig. \ref{fig_obs}. For the experiments with one obstacle, only the right metal plate in Fig. \ref{fig_obs} is present. These layouts generate progressively more challenging propagation conditions by increasing blockage and multipath effects.
Each combination of \ac{UE} configuration and obstacle layout was repeated three times. Although the robot trajectory is highly repeatable, slight deviations occur due to wheel slip. Similarly, the human participant cannot reproduce identical movements across runs. Consequently, accurate position measurements from the motion-capture system are provided for every experiment.

\section{Post-processing}\label{postprocessing}
To improve data quality and consistency across measurements, several post-processing steps are applied to both the \ac{CSI} and motion-capture data. These steps compensate for synchronization imperfections, hardware-induced distortions, and occasional motion-capture tracking losses while preserving the underlying propagation characteristics and user trajectories.

\subsection{CSI}

To correct the \ac{CSI} measurements of the coarse synchronized robot, two corrections are applied. First, a phase correction is required to compensate for the local oscillator offset due to the lack of a shared reference clock. Secondly, a timing correction is required to account for the coarse synchronization between the robot \ac{UE} and the \ac{BS} frame schedule. These errors are estimated based on a dedicated set of calibration samples at the start of each measurement. During this period, the robot and its environment are static. The corrections are applied as follows: first, the \ac{CIR} is obtained from the measured \ac{CSI}, and the phase drift is identified and fitted to a linear regression model. Since the strongest propagation path varies during the calibration period due to the coarse synchronization, a single path is selected at random. The analysis is then restricted to the time interval within the calibration period where this path remains the strongest. Under the assumption that the local oscillator offset is constant during the period of the measurement, we compensate for the linear drift over the whole measurement. 
Next, the delay corresponding to the strongest propagation path is identified; this delay corresponds to the \ac{LoS} propagation path. The time delay is compensated by identifying the delay drift over the calibration period and rolling the \ac{CIR} so that all the strongest propagation paths align in the lowest-delay bin. The previous steps are performed for each measurement of the robot \ac{UE}.

To compensate for hardware-induced phase incoherence across the subcarrier and antenna dimensions, a phase calibration procedure \cite{qing} is applied to the measured \ac{CSI}. Using a reference measurement with known transmitter and receiver positions, an ideal channel response is generated based on the propagation distances between the transmitter and each receiver. The frequency-dependent phase offsets along the subcarrier dimension are first estimated by comparing the measured \ac{CSI} with the ideal channel model using a least-squares fitting procedure. Subsequently, the antenna-dependent spatial phase offsets are estimated by comparing the measured response after range processing with the ideal \ac{LoS} channel response. Finally, the measured \ac{CSI} is normalized by the estimated phase offsets, thereby reducing hardware-dependent phase distortions and ensuring that the remaining channel variations predominantly reflect the wireless propagation environment rather than measurement-system imperfections.

\subsection{Positions}\label{postprocessing_mocap}
A specific filtering and labeling methodology was implemented to identify each tracker and correct for minor camera misalignments in the motion-capture system. For any given frame, the active markers belonged exclusively to either the robot or the human subject, as the coordinates of the static elements (e.g. reference points, calibration positions) were measured independently in static experiments. Because the robot's markers were configured in a rigid rectangle, the algorithm first isolates the four points that best fit these geometric proportions. Any misaligned data points in the immediate vicinity of this rectangle are then cleared to eliminate jitter for the robot's trajectory. Following this segmentation, the remaining markers are averaged to determine the human subject's position.

It is worth noting that due to the \ac{FOV} limitations of the camera setup, human tracker data is consistently lost at one specific trajectory point. To compensate for this, we interpolated the missing coordinates by assuming a linear trajectory at a constant velocity, consistent with the human's intended walking pattern. A similar interpolation approach is applied to handle any other small marker occlusions during the experiments. The interpolated points are shown in red in Fig. \ref{fig_traj}.


\section{Data Description and Organization}\label{description}
To facilitate reuse by the research community, the dataset is organized according to the measurement environment, \ac{UE} constellation, and experiment repetition. The complete dataset contains approximately 45 minutes of measurements and occupies 24.7 GB of storage. The directory structure is organized as follows:
\dirtree{%
.1 calibration.
.1 experiments.
.2 no\_obstacles.
.3 all.
.4 run\_0.
.4 run\_1.
.4 run\_2.
.3 bot.
.4 \dots.
.3 human.
.4 \dots.
.3 static.
.2 one\_obstacle.
.3 \dots.
.2 two\_obstacles.
.3 \dots.
}
The calibration directory contains all measurements required for gain and phase calibration of the antenna array.

\begin{figure*}
    \centering
    \includegraphics[width=\linewidth]{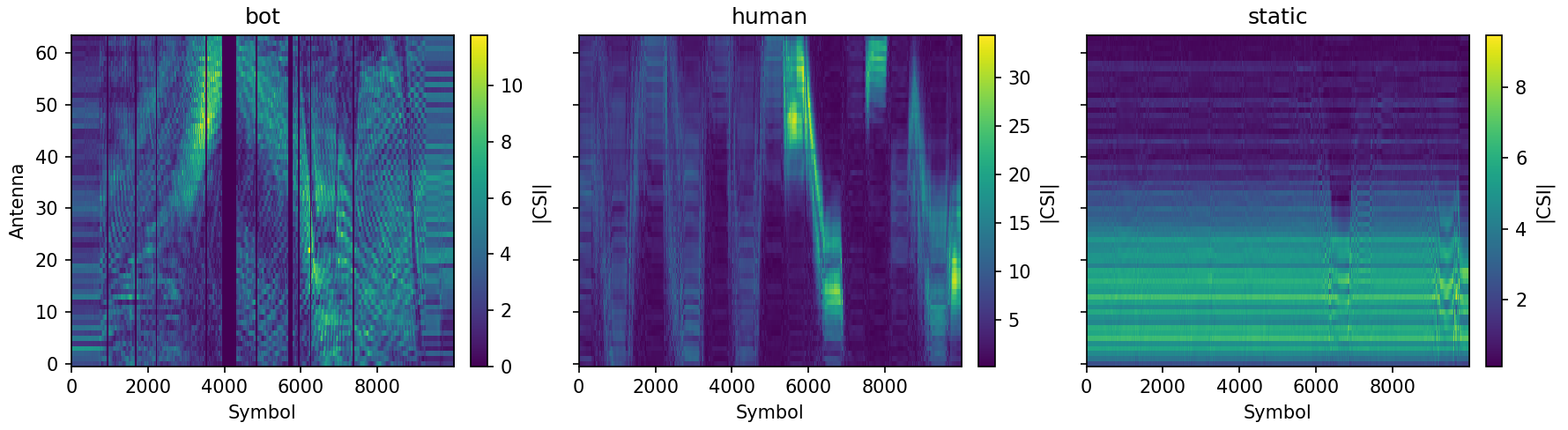}
    \caption{Visualization of the \ac{CSI} magnitude during a multi-user experiment without obstacles. Shown is the subcarrier-averaged \ac{CSI} magnitude at each of the 64 antennas over time for the robot (left), human (middle), and static (right) \ac{UE}s. Mobility patterns, blockage effects, and occasional robot-UE connection losses can be observed.}
    \label{fig:heatmaps}
\end{figure*}

The directory includes:
\begin{itemize}
    \item \texttt{antenna\_positions.npy}: Contains a $64 \times 3$ array of the 3D \ac{ULA} antenna positions.
    \item \texttt{calibration\_positions.npy}: Contains a $9 \times 3$ array of the 3D positions of the \ac{UE}'s reference calibration locations. The third coordinate (z-axis) is uniformly set to 0 for all positions. While all three \ac{UE}s share the same (x, y) coordinates, their respective z-coordinates differ. To assign the actual z-coordinate for each \ac{UE} at its calibration position, the following values (in millimeters) should be applied: static: 1000, human: 990, and bot: 120.
    \item \texttt{statici\_humanj\_botk.h5}: 9 files containing each a $100 \times 64 \times 100 \times 3$ complex array of the \ac{CSI} captured for the three \ac{UE} at different positions. The indices i, j, k in the filename range from 1 to 9, referring to the position in the corresponding row in calibration\_positions.npy. The complex array is indexed by "channels" in the h5 file. The first dimension (100) corresponds to the samples, the second dimension (64) to the antennas, the third dimension (100) to the subcarriers and the fourth dimension (3) to the \ac{UE}s, where the \ac{UE} dimension contains the robot \ac{UE}, human \ac{UE}, and static \ac{UE}, respectively.
\end{itemize}
The experiments directory contains all tracking measurements. Experiments are first grouped by obstacle configuration (no\_obstacles, one\_obstacle, and two\_obstacles) and subsequently by \ac{UE} configuration (all, bot, human, and static). Each mobility experiment contains three repetitions stored in separate run folders. Finally, each run directory contains a \texttt{csi\_location.h5} file encompassing:
\begin{itemize}
    \item \texttt{channels}: A complex-valued dataset containing the \ac{CSI} captured for the experiment.
    \begin{itemize}
        \item Single \ac{UE} case: A 3D array of shape $10\,000 \times 64 \times 100$, corresponding to samples, antennas and subcarriers.
        \item Multi-\ac{UE} case: If all three \ac{UE}s are present, this expands to a 4D array of shape $10\,000 \times 64 \times 100 \times 3$, where the final dimension indexes the respective \ac{UE}, following the same structural convention as the calibration \ac{CSI} files.
    \end{itemize}
    
    \item \texttt{positions}: An HDF5 group containing individual 2D ground-truth coordinate datasets for each active \ac{UE}, named by their respective roles:
    \begin{itemize}
        \item \texttt{bot} or \texttt{human}: A $10\,000 \times 2$ dataset recording the dynamic 2D positions $(x, y)$ mapped across the total collected samples.
        \item \texttt{static}: A 1D coordinate vector of length 2 tracking the fixed location $(x, y)$ of the stationary \ac{UE}.
    \end{itemize}
    
    \item \texttt{human\_interpolated\_indices}: An array of integer indices mapping to the \texttt{positions/human} dataset. This explicitly identifies specific sample points where the position data was interpolated rather than directly captured by the physical motion-capture system. This entry is only present for experiments featuring the human \ac{UE}.
\end{itemize}
The data in the static folder follows the same structure. 
Fig. \ref{fig:heatmaps} illustrates the \ac{CSI} magnitude recorded during a representative multi-user experiment without obstacles. The figure shows the average \ac{CSI} magnitude across subcarriers for each antenna as a function of time. Distinct mobility patterns of both the robot and human \ac{UE}s are clearly visible, while the impact of human-induced blockage can also be observed in the static \ac{UE} measurements. This demonstrates the rich temporal and spatial dynamics contained in the dataset and highlights its suitability for tracking, localization, and wireless sensing applications.

\section{Examples of Use}\label{use}
The proposed dataset enables research in wireless localization, tracking, sensing, and machine learning. The combination of massive \ac{MIMO} \ac{CSI}, motion-capture ground truth, controlled obstacle layouts, and repeated experiments makes it suitable for benchmarking both model-based and data-driven approaches.
\begin{itemize}
    \item \ac{UE} tracking and trajectory estimation: The primary application of the dataset is the development and evaluation of \ac{CSI}-based tracking algorithms. The mobility experiments provide continuous position measurements of both robotic and human-carried \ac{UE}s, enabling the study of trajectory reconstruction, state estimation, and motion prediction under different propagation conditions.
    \item Localization and channel charting: The availability of accurate position labels makes the dataset suitable for supervised localization methods as well as self-supervised techniques such as channel charting. The repeated experiments further facilitate studies of spatial consistency and model generalization across measurement runs.
    \item Human versus robotic mobility: The dataset includes both robot-mounted and human-carried \ac{UE}s. While the robot follows a predefined and repeatable trajectory, the human participant moves with varying walking speeds and natural motion patterns. This enables investigations into the impact of motion dynamics, body shadowing, and user behavior on \ac{CSI} measurements and tracking performance.
    \item Multi-user sensing and user discrimination: The scenarios containing simultaneous static, robotic, and human \ac{UE}s can be used to evaluate multi-user tracking, user identification, and the separation of multiple channel signatures in shared environments.
    \item Robustness to environmental changes: The three room layouts with zero, one, and two obstacles provide a controlled framework for studying the effects of blockage and multipath propagation. Researchers can evaluate how well algorithms trained in one environment generalize to different environmental conditions.
    \item Passive versus active sensing: The human and robot \ac{UE} have both an active transmitter but can also be sensed passively using the signals from the static transmitter bounding on them.  The dataset hence allows comparison of active and passive sensing, fusion of active and passive sensing, and passive sensing with static versus moving transmitters.
    \item Machine learning and \ac{ISAC} applications: The dataset can be used to benchmark supervised and sequential learning architectures, including convolutional neural networks, recurrent networks, transformers, and graph-based models. Furthermore, it supports broader \ac{ISAC} applications such as motion detection, occupancy sensing, and environmental awareness.
\end{itemize}
Overall, the combination of static and mobile users, robot and human mobility, multi-user experiments, controlled obstacle configurations, and accurate ground-truth positioning makes the dataset a versatile benchmark for \ac{CSI}-based localization, tracking, and sensing research.

\section{Conclusions}\label{conclusions}
This paper presented a new massive \ac{MIMO} \ac{CSI} dataset for \ac{UE} tracking collected using the 64-antenna KU Leuven massive \ac{MIMO} testbed and a motion-capture system providing accurate position labels. The dataset contains measurements from static, robotic, human-carried, and multi-user scenarios recorded under three different obstacle configurations. By combining realistic user mobility, controlled environmental variations, and repeated experiments, the dataset enables systematic evaluation of \ac{CSI}-based localization, tracking, sensing, and machine learning algorithms.

Compared to existing publicly available \ac{CSI} datasets, the proposed dataset uniquely combines continuous mobility measurements, controlled obstacle layouts, multi-user scenarios, repeatable experiments, and motion-capture-based ground truth within a single measurement campaign. The dataset is expected to support future research on wireless sensing, \ac{ISAC}, channel charting, localization, and data-driven \ac{UE} tracking for beyond-5G and 6G networks.

\bibliographystyle{ieeetr}
\bibliography{references}

\end{document}